\documentclass[aps,prl,reprint,superscriptaddress,amsmath,amssymb]{revtex4-2}

\usepackage{graphicx}
\usepackage{dcolumn}
\usepackage{bm}
\usepackage{siunitx}
\usepackage{xcolor}
\usepackage{hyperref}
\usepackage{soul}
\usepackage{mathtools}
\usepackage{cleveref}
\hypersetup{
    colorlinks=true,
    linkcolor=blue,
    citecolor=blue,
    urlcolor=blue
}

\begin{document}

\title{Exact Multifield Perturbations Beyond de Sitter}

\author{Margherita Putti}
\email{m.putti@rug.nl}
\affiliation{Van Swinderen Institute for Particle Physics and Gravity,\\[0.15cm]
University of Groningen, Nijenborgh 3, 9747 AG Groningen, The Netherlands}
\affiliation{Dutch Institute for Emergent Phenomena, The Netherlands}

\author{Diederik Roest}
\email{d.roest@rug.nl}
\affiliation{Van Swinderen Institute for Particle Physics and Gravity,\\[0.15cm]
University of Groningen, Nijenborgh 3, 9747 AG Groningen, The Netherlands}


\begin{abstract}
We derive solutions for inflationary backgrounds with turns in field space that are exact in constant Hubble flow parameter, turn rate, and entropy mass. Identifying the curvature momentum and the entropy perturbation as relevant variables, we show that the mode equations obey a coupled Bessel system, with Bessel indices set by the Hubble flow parameter and entropy mass. We prove that systems with integer-shifted Bessel indices are canonically equivalent and {construct outgoing solutions for continuous shifts}. Imposing Bunch-Davies initial conditions, we construct the exact mode functions and calculate the late-time power spectra. It follows that turning suppresses the tensor-to-scalar ratio while leaving the curvature spectral index invariant. To our knowledge, this is the first exact solution for multifield inflation beyond slow roll that is compatible with CMB observations. 
\end{abstract}

\maketitle

\section{Introduction}

Originally proposed to explain the large-scale smoothness of the observable Universe, inflation now receives its strongest support from its predictions of primordial quantum fluctuations~\cite{MukhanovChibisov:1981,GuthPi:1982,Starobinsky:1982perturbations}. Scalar fluctuations during inflation are thought to have seeded the observed power spectrum of temperature anisotropies in the Cosmic Microwave Background (CMB). Observations also provide constraints on higher-point correlation functions, such as the (non-Gaussian) bispectrum, as well as on primordial tensor fluctuations.

A central role in this approach is played by curvature fluctuations. These are Goldstone modes of time translation symmetry, which is spontaneously broken during inflation~\cite{Cheung:2007eft}. The dynamics of curvature modes is therefore constrained by the background behaviour. For the most symmetric case of de Sitter (dS) evolution, the fluctuations are exactly massless. Moreover, the combination of dilatations and dS boosts implies that the resulting power spectrum is scale invariant ($n_s=1$), in contrast with the observed scale dependence \cite{Planck:inflation2018, AtacamaCosmologyTelescope:2025blo}.

Interestingly, one can retain a form of dilatation symmetry while giving up dS boosts. At the background level, this corresponds to power-law inflation \cite{Lucchin:1984yf}, corresponding to taking the first Hubble flow parameter $\epsilon = - \dot H / H^2$ constant (and vanishing higher-order Hubble flow parameters). As a single-field model, its mode equations retain a scale-free form and admit exact solutions (given by Hankel functions) without a slow-roll approximation~\cite{Lyth:1992, Stewart:1993}. This modifies the spectral index to $n_s = 1- 2 \epsilon / (1-\epsilon)$, allowing for the observed value with percent-level $\epsilon$, while the squeezed-limit bispectrum is $f_{NL} = \tfrac56 \epsilon / (1-\epsilon)$~\cite{Maldacena:2002vr, Sreenath:2014away}. However, with only curvature fluctuations in the scalar sector, this background generates too many tensor modes ($r = 16 \epsilon$), in conflict with observational constraints~\cite{BK:2021,Balkenhol:2025inflation}.

In multifield inflation, a bend in the trajectory during inflation~\cite{Gordon:2000hv,Wands:2002twofield} (or immediately after it, see e.g.~\cite{Gorgulho:2026encore}) can convert entropy perturbations into curvature perturbations, enhancing scalar power and reducing $r$. This mechanism is central to quasi-single-field and rapid-turn inflation, even when the entropy field is heavy \cite{Chen:2009zp,Achucarro:2010da,Achucarro:2012sm,Bjorkmo:2019fls,Christodoulidis:enhanced}.
This mixing need not obey the slow-roll suppression of the canonical single-field bispectrum, thus generating sizable non-Gaussianity~\cite{Chen:2009zp,Arkani-Hamed:2015bza}. The resulting momentum dependence carries information about the additional fields: quasi-single-field models admit shapes interpolating between local and equilateral behavior, while sufficiently massive fields can produce oscillatory dependence in squeezed configurations. Predicting these requires control over the coupled modes and their interactions, which is especially challenging when strong turning makes an expansion around uncoupled modes inadequate.

Interestingly, recent work obtained exact constant-turn solutions in the quasi-dS limit with $\epsilon \to 0$~\cite{Huenupi:2026exact}. These were used to demonstrate that strong mixing can substantially change bispectrum shapes, even for interactions producing equilateral non-Gaussianity at weak mixing~\cite{Huenupi:2026strongmixing,Pinol:2026xnl,Pinol:2026hey,Belrhali:2026strongmixing,Huenupi:2026unequalspeeds}. These results motivate extending exact solutions beyond the quasi-dS approximation. 

In this Letter, we identify curvature momentum and entropy perturbation as variables in which power-law inflation, for constant $\epsilon$, turn rate and entropy mass, reduces to a coupled Bessel system with two Bessel indices. At equal indices, the coupled system separates into normal modes with exact Whittaker solutions. Away from this locus, two canonical transformations organize the coupled Bessel equations into a lattice. We outline an outgoing integral representation for exact solutions with Bunch-Davies initial conditions. This gives the curvature spectrum as a closed Gamma-function expression,  generalizing the special case with $\epsilon=0$ of \cite{Huenupi:2026exact}. We discuss the observational implications: for specific \(\epsilon\), the multifield predictions can comply with the observational bounds on \(n_s\)–\(r\), inviting subsequent exploration of bispectra. 

\clearpage

\section{Single-field canonical equivalence}
We first introduce the curvature momentum as the perturbation variable in single-field inflation, where it obeys a free-oscillator equation in the dS limit. We implement this choice through a canonical transformation.

For a single curvature perturbation $\mathcal R$, the quadratic Lagrangian is
(a prime denotes differentiation with respect to conformal time $\eta$)
\begin{align}
\mathcal{L} =  M_{\rm Pl}^2 \, \epsilon a^2 \left[(\mathcal R')^2-(\nabla\mathcal R)^2\right] \,,
\label{single_field_action}
\end{align}
We next introduce the Mukhanov--Sasaki variable $u\equiv z\mathcal R$, with
$z\equiv a\sqrt{2\epsilon}M_{\rm Pl}$
\cite{Sasaki:1986hm,Mukhanov:1988jd}. Each Fourier mode with comoving
wavenumber $k>0$ obeys
\begin{align}
\left[-\partial_\eta^2+\frac{z''}{z}-k^2\right]u=0\,.
\label{Mukhanov}
\end{align}
where we suppress the Fourier labels on the modes $u$.

To make the curvature momentum our coordinate, we subtract the total derivative $\frac12(u^2 z'/z)'$ from the standard Mukhanov--Sasaki Lagrangian and perform a Legendre transformation to the Hamiltonian
\begin{equation}
 \mathcal H_u =
 \tfrac12 \pi_u^2 + Wu\pi_u + \tfrac12k^2u^2 \,,
 \quad
 W \equiv \frac{z'}{z} \,, \label{Ham-u}
\end{equation}
with conjugate momentum $\pi_u = u'-Wu$. We now switch to use the latter as a dynamical coordinate (up to a constant rescaling) via the canonical transformation
\begin{equation}
 (u, \pi_u) \rightarrow (p, \Pi_p) = (-\frac{\pi_u}{k}, k u + \frac{W \pi_u}{k}) \,, \label{def-p}
\end{equation}
with Hamiltonian
\begin{align}
 \mathcal H_p =\tfrac12 {\Pi_p^2}+ \tfrac12 \left(k^2+W'-W^2\right) p^2 \,, \label{Ham-p}
 \end{align}
with conjugate momentum $\Pi_p = p'$.

The variable $u$ is encoded in the new momentum, and can be recovered from $p$ as
\begin{equation}
 u=\frac{1}{k}\left(\partial_\eta+W\right)p \,. \label{reconstruction-u}
\end{equation}
In turn, the dynamics for the new variable $p$ follow from its Hamiltonian and are given by
\begin{equation}
 \left[-\partial_\eta^2+W^2-W'-k^2\right]p=0 \,.
 \label{eom-momentum}
\end{equation}
Compared with the equation for $u$, the effective potential changes from $W^2+W'$ to $W^2-W'$ (familiar from supersymmetric quantum mechanics \cite{Cooper:1994eh}).
This difference makes the momentum description particularly simple in the dS limit, where $a =- 1 / (H\eta)$, and hence $W'=W^2$, yielding
\begin{equation}
- p'' = k^2 p ,\qquad p\propto e^{\pm ik\eta}.
\end{equation}
In dS, the canonical momentum behaves as a conformally coupled scalar, and thus does not feel the expansion of spacetime (while of course the curvature perturbation $\mathcal R= u/z$ does).

Away from dS, the momentum equation \eqref{eom-momentum} keeps the time dependence. For power-law inflation, $a\propto(-\eta)^{1/(\epsilon-1)}$ with constant $0<\epsilon<1$ \cite{Lucchin:1984yf,Lyth:1992,Stewart:1993}, it takes the Bessel form
\begin{equation}
    \left[-k^2 - \partial_\eta^2 + \frac{\nu_p^2-\frac14}{\eta^2} \right] p = 0 \,, \quad \nu_p = \frac12 \frac{1+\epsilon}{1-\epsilon} \,. \label{Bessel}
 \end{equation}
The corresponding Hamiltonian \eqref{Ham-p} in this case reads
\begin{align}
 \mathcal H_p = \frac{\Pi_p^2}{2}+\left(k^2-\frac{\nu_p^2-\tfrac14}{\eta^2}\right)\frac{p^2}{2},
\end{align}
with uniform scaling under 
 \begin{align} \eta \rightarrow c \eta \,, \quad
 k \rightarrow k / c \,, \quad \Pi_p \rightarrow \Pi_p / c \,,
  \end{align}
as a consequence of the dilatation symmetry. The dS limit corresponds to $\nu_p=1/2$.

Remarkably, different indices $\nu_p$ can describe equivalent systems. In particular, the following canonical transformation on $(p_\nu,\Pi_\nu)$ raises the Bessel index $\nu$ by one:
\begin{align}
\begin{pmatrix}
p_{\nu+1}\\[2pt]
\Pi_{\nu+1}
\end{pmatrix}
=\frac{1}{k}
\begin{pmatrix}
\omega_\nu & -1\\[2pt]
k^2-\omega_\nu^2 & \omega_\nu
\end{pmatrix}
\begin{pmatrix}
p_\nu\\[2pt]
\Pi_\nu
\end{pmatrix} \label{canonical-single}
\end{align}
where $\omega_\nu\equiv (\nu + \tfrac12)/\eta$. This map preserves the symplectic form and relates solution spaces at
indices $\nu$ and $\nu+1$. The reconstruction \eqref{reconstruction-u} provides a familiar example:
$u$ obeys a Bessel equation with index $\nu+1$. Iterative application of \eqref{canonical-single} generates an infinite ladder \footnote{In the dS case, the levels with $\nu=\tfrac52,\tfrac72,\ldots$ fill out the discrete series of unitary
irreducible representations, all with negative effective mass squared;
see e.g.~\cite{Hinterbichler:2026xqf}.}.

To explore noninteger shifts, we introduce variables in which the unit shift is just a simple derivative:
\begin{equation}
 \chi_\nu\equiv y^{-\nu / 2-1/4}p_\nu \,, \quad  y\equiv\frac{k^2\eta^2}{4} \,.
\end{equation}
For $\eta<0$, fixing the same Bunch--Davies phase at each index gives the upper row of \cref{canonical-single} as
 \begin{align}
   \chi_{\nu+1} = -i \partial_y \chi_\nu .
 \end{align}
This invites the use of plane wave solutions, that is going to Fourier space, where differentiation acts by multiplication $\partial_y \leftrightarrow i\kappa$. Repeated unit shifts correspond to integer powers of $\kappa$. Extending this to a noninteger $\alpha$ shift gives
 \begin{equation}
  \begin{aligned}
  \widehat\chi_{\nu+\alpha}(\kappa)
    &=\kappa^\alpha\widehat\chi_\nu(\kappa),\\
  \chi_{\nu+\alpha}^{\rm BD}(y)
    &=\int_{0}^\infty\frac{d\kappa}{2\pi}\,
    \widehat\chi_{\nu+\alpha}(\kappa)e^{i\kappa y},
  \end{aligned}
  \end{equation}
 with $ \widehat\chi_\nu(\kappa)$ the Fourier transform of the outgoing mode~\footnote{For $y>0$ we use the outgoing Hankel solution. Its continuation from the upper half $y$-plane has Fourier support on $\kappa\geq0$, giving the lower limit in the integral.}.
This will result in the Hankel solutions for all values of $\nu$. We will encounter a similar structure in the multifield case, where the Fourier plane wave will be replaced by a Hankel kernel.

\clearpage

\section{Multifield normal modes}
\label{sec:two_field}
We now turn to the two-field system, where a turn of the background trajectory
couples the curvature perturbation $\mathcal R$ to the entropy perturbation
$\mathcal S$.

We consider two-field inflation described by a minimally coupled,
two-derivative nonlinear sigma model with a field-space metric \footnote{More general multifield effective theories may contain additional quadratic operators, see e.g.~\cite{Pinol:2024arz}}. After projection onto the adiabatic and entropy directions, the quadratic action
for the curvature and entropy perturbations is given by (see e.g.~\cite{Langlois:2008mn,Gong:2011uw})
\begin{equation}
 \begin{aligned}
 S={}&M_{\rm Pl}^2\int d\eta\,d^3\boldsymbol x\,\epsilon a^2
 \left[\left(\mathcal R'-aH\lambda\mathcal S\right)^2
 -(\nabla\mathcal R)^2\right.\\
 &\left.\hspace{5mm}+ (\mathcal S')^2-(\nabla\mathcal S)^2
 - m_{\mathcal S, \rm eff}^2 (a \mathcal S)^2\right].
 \end{aligned}
 \label{action_quad}
\end{equation}
Here $\lambda$ is the dimensionless turn rate. \footnote{Denoting the unit tangent and normal to the background
trajectory by $T^I$ and $N^I$, we define
$(\mathcal R,\mathcal S)=(Q_\parallel,Q_\perp)/
(\sqrt{2\epsilon}M_{\rm Pl})$ in spatially flat gauge
and $\lambda\equiv 2\Omega/H$, where
$D_tT^I=\Omega N^I$.} Moreover, the effective entropy mass
$m_{\mathcal S,\mathrm{eff}}^2 \equiv m_{\mathcal S}^2+H^2\lambda^2$ is a combination of the entropy mass and turn rate, and determines the superhorizon behavior of the entropy mode \cite{Renaux-Petel:2015mga}.

For the canonical fields $(u,s)\equiv z(\mathcal R,\mathcal S)$, the momentum conjugate to $u$ is
$\pi_u=u'-Wu-k\Lambda s$ with $W=z'/z$ and $\Lambda\equiv (aH/k) \lambda$. The canonical transformation to curvature momentum $p$ and its conjugate momentum is still given by \eqref{def-p}. In terms of $(p,s)$, the Hamiltonian reads
\begin{equation}
\begin{aligned}
\mathcal H_{p,s} = &
\frac12 \Pi_p^2 + \frac12 \pi_s^2
+ \frac12 \left(k^2 + W' - W^2\right)p^2 + \\
&+ \frac12 \left(k^2 + a^2 m_{\mathcal S,\mathrm{eff}}^2
- W' - W^2\right)s^2
- k^2 \Lambda ps .
\end{aligned}
\end{equation}
The EOMs for the two coordinates are
\begin{align}
 p''+\left[k^2+W'-W^2\right]p&=k^2 \Lambda s\,,\notag\\
 s''+\left[k^2+a^2 m_{\mathcal S,\mathrm{eff}}^2 - W'-W^2\right]s&=k^2 \Lambda p\,.
 \label{coupled_eta_equations}
\end{align}
Thus the curvature momentum removes the derivative mixing and leaves two oscillators with a symmetric, generally time-dependent coupling.

Due to the time-dependent couplings in \eqref{coupled_eta_equations}, this system cannot in general be decoupled through a constant rotation. This is instead possible when its two diagonal   ``frequencies'' coincide, namely on the locus
\begin{equation}
 a^2m_{\mathcal S,\mathrm{eff}}^2=2W'.
 \label{equal-freq}
\end{equation}
On this equal-frequency locus, the system separates into two normal modes with
  \begin{align}
  (p,s)_\pm=\frac{1}{\sqrt{2}}(v_\pm,\pm v_\pm) \,. \label{normal-modes}
  \end{align}
Each obeys a decoupled equation,
\begin{equation}
 v_\pm''+\left[k^2+W'-W^2\mp k^2 \Lambda\right]v_\pm=0.
 \label{pw_general}
\end{equation}
This holds for any FRW background, including a time-dependent turn rate, provided \cref{equal-freq} is satisfied.

As an example, consider the dS limit, $W=-1/\eta$, with
$m_{\mathcal S,\mathrm{eff}}^2=2H^2$ such that both frequencies are equal. A pulse-like turn rate
\begin{equation}
 \lambda(\eta)=4\lambda_\star
 \frac{\eta\eta_\star}{(\eta+\eta_\star)^2},\qquad \eta_\star<0.
\end{equation}
vanishes at early and late times and reaches its extremum at
$\eta=\eta_\star$. With $X\equiv-k(\eta+\eta_\star)$ and
$X_\star \equiv -k\eta_\star$, \cref{pw_general} becomes a pair of Bessel equations
with indices $\rho_\pm^2=\tfrac14\pm4\lambda_\star X_\star$. Their
Bunch--Davies solutions are proportional to $\sqrt X\,H_{\rho_\pm}^{(1)}(X)$.

As a second example, we again consider power-law inflation with constant $\epsilon$, $\lambda$ and $m_{\mathcal S}^2/H^2$~\cite{Christodoulidis:scaling}. In terms of $x\equiv-k\eta$, the system takes the form of coupled Bessel operators (where dots denote derivatives w.r.t.~$x$),
 \begin{equation}
  \ddot Q +\mathbb K_{\nu_p,\nu_s}Q=0 \,, \label{coupled-Bessel}
 \end{equation}
for the doublet $Q\equiv(p,s)^{\mathsf T}$ in terms of
\begin{equation}
 \mathbb K_{\nu_p,\nu_s}(x)
 =I+\frac gx\sigma_1-\frac1{x^2}
 \begin{pmatrix}
 \nu_p^2-\frac14&0\\
 0&\nu_s^2-\frac14
 \end{pmatrix} \,, \label{coupling-matrix}
\end{equation}
with Bessel indices
\begin{equation}
 \nu_s^2 = (\nu_p+1)^2 - \frac{m_{\mathcal S,\mathrm{eff}}^2}
 {(1-\epsilon)^2 H^2} \,,
 \label{entropy_mass_index}
\end{equation}
and $\nu_p$ in \eqref{Bessel} while $g\equiv-\lambda/(1-\epsilon)$. The corresponding Hamiltonian reads
 \begin{equation}
  \mathcal H_{\nu_p,\nu_s}
  =\tfrac12 P^{\mathsf T} P
  +\tfrac12 Q^{\mathsf T}
  \mathbb K_{\nu_p,\nu_s}(x) Q,
 \label{multifield_hamiltonian}
\end{equation}
where the momentum doublet is given by $P=\dot{Q}$.  Note that $\nu_s^2$ can be positive or negative, for light and heavy fields respectively; we choose $\nu_s\ge 0$ for light fields and $\nu_s=i\mu$ with $\mu>0$ for heavy fields.

At early times, the dependence on the Bessel indices drops out, and the asymptotics can be solved exactly. We take the solutions to be the two independent Bunch--Davies channels:
\begin{equation}
 \begin{pmatrix}p_\pm\\s_\pm\end{pmatrix}
 \sim\frac{1}{\sqrt{2}}\begin{pmatrix}1\\\pm1\end{pmatrix}
 \frac{e^{ix}x^{\pm ig/2}}{\sqrt{2k}},\qquad x\to\infty.
 \label{BD_channels}
\end{equation}
Here $p_\pm$ and $s_\pm$ are the curvature-momentum and entropy components of each channel. The phase $e^{ix}=e^{-ik\eta}$ selects positive frequency, while $x^{\pm ig/2}$ are the phases coming from the Coulomb-like interaction.

To obtain exact solutions at all times, we restrict to the general equal-frequency condition \cref{equal-freq}. For power-law inflation, this becomes $m_{\mathcal S,\mathrm{eff}}^2 = 2 (1-\epsilon) H^2$, in which case both indices coincide: $\nu_p = \nu_s = \nu$. The normal modes are then subject to
\begin{equation}
 \left[\partial_x^2+1\pm\frac gx
 -\frac{\nu^2-\frac14}{x^2}\right]v_\pm=0,
\end{equation}
and the Bunch--Davies solutions are
\begin{equation}
 v_\pm(x) = \frac{2^{\mp ig/2}e^{\mp\pi g/4}}{\sqrt{2k}} W_{\pm ig/2,\nu}(-2ix).
\end{equation}
These Whittaker modes provide an exact seed for the index transformations constructed below.

\clearpage

\section{Multifield canonical equivalence}
\label{sec:Darboux_multi}

The case of power-law inflation with constant turn rate has additional structure away from the equal-frequency locus: as we will outline, it consists of two coupled Bessel oscillators with again a ladder structure of canonically equivalent Hamiltonians. 

Analogously to the single-field case \eqref{canonical-single}, we consider the phase-space map
\begin{equation}
 \begin{pmatrix}
  \widetilde Q\\
  \widetilde P
 \end{pmatrix}
 = \frac1\gamma
 \begin{pmatrix}
  \mathbb W&-\mathbb I\\
  \gamma^2\mathbb I-\mathbb W^2&\mathbb W
 \end{pmatrix}
 \begin{pmatrix}
  Q\\
  P
 \end{pmatrix}.
 \label{multifield_canonical_map}
\end{equation}
For a symmetric and time-dependent $\mathbb W$, this map is canonical. We consider two choices that relate Bessel systems with different indices.

The first canonical transformation increases both Bessel indices and hence is common (C), and has
\begin{equation}
    \begin{aligned}
 \mathbb W_C&=
 \frac1x
 \begin{pmatrix}
 \nu_p+\frac12&0\\
 0&\nu_s+\frac12
 \end{pmatrix}
 -\frac{g}{2\nu_++1}\sigma_1
\end{aligned}
 \label{common_canonical_data}
\end{equation}
and $ \gamma_C^2=1+\frac{g^2}{(2\nu_++1)^2}$.
We used $\nu_\pm\equiv\tfrac12(\nu_p\pm\nu_s)$. This maps
     $(\nu_p,\nu_s) \rightarrow (\nu_p+1,\nu_s+1)$, 
or equivalently $\nu_+ \to \nu_++1$ at fixed $\nu_-$.

The second canonical transformation acts oppositely on both Bessel indices and hence is transverse (T). It has
\begin{equation}
  ( \mathbb W_T, \gamma_T ) = ( \mathbb W_C, \gamma_C ) \vert_{\nu_s \rightarrow - \nu_s} \,,
 \label{transverse_canonical_data}
\end{equation}
and maps
   $  (\nu_p,\nu_s) \rightarrow (\nu_p+1,\nu_s-1)$, 
shifting $\nu_-$ up by one at fixed $\nu_+$.

\begin{figure}[t]
    \vspace{-0.6cm}
 \centering
  \includegraphics[width=0.8\linewidth]{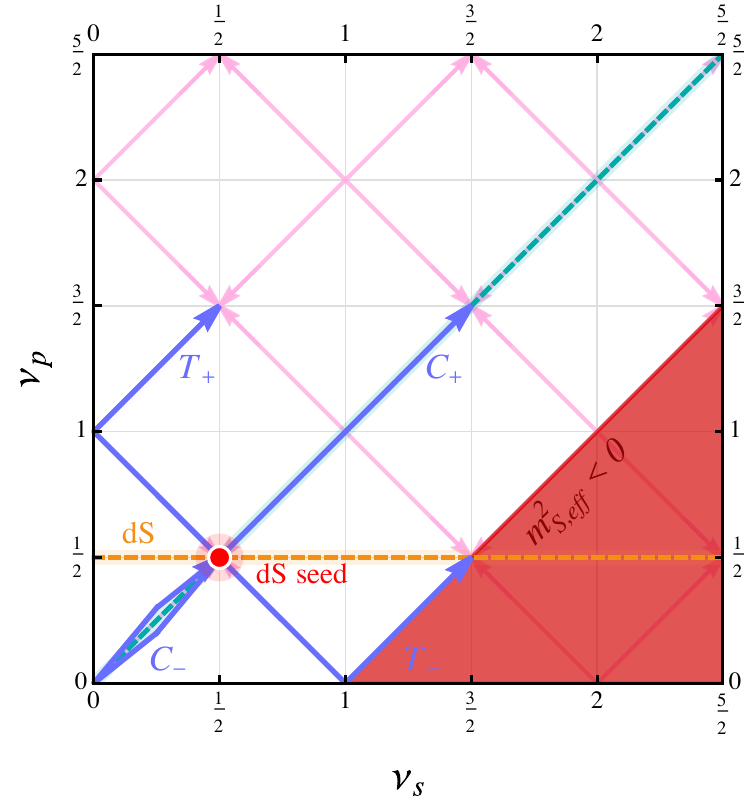}
    \vspace{-0.35cm}
 \caption{\it The lattice of canonically equivalent systems generated by the two transformations $C$ and $T$. The red dot at $(\nu_p,\nu_s)=(1/2,1/2)$ denotes the conformal dS seed. The horizontal yellow line  at $\nu_p = 1/2$ indicates the other dS cases. The equal-frequency locus at $\nu_s = \nu_p$ is the diagonal green line. Different operations on e.g.~the conformal dS seed are indicated by the blue arrows. The red region indicates negative effective isocurvature mass squared. The boundary is given by $\nu_s = \nu_p + 1$.}
 \label{fig:darboux_lattice}
 \vspace{-0.25cm}
\end{figure}

Denote the common and transverse unit maps by $C^+_{\nu_+,\nu_-}$ and
$T^+_{\nu_+,\nu_-}$, while superscripts $-$ denote the inverse operations. These generate the lattice illustrated in Fig.~\ref{fig:darboux_lattice}. 
Note that this lattice is mirror symmetric in both axes, as \eqref{coupling-matrix} does not depend on the sign of the indices. 
We will be mainly interested in the case $m_{\mathcal S,\mathrm{eff}}^2 > 0$, as this leads to a decay of isocurvature modes and hence freezing of curvature modes on superhorizon scales. It follows from \eqref{entropy_mass_index} that the boundary of this region is given by $\nu_p+1 = \nu_s$.

On the lattice spanned by canonical transformations, it turns out that unit shifts commute,
\begin{equation}
 T^+_{\nu_++1,\nu_-}C^+_{\nu_+,\nu_-}
 =C^+_{\nu_+,\nu_-+1}T^+_{\nu_+,\nu_-}.
 \label{lattice_flatness}
\end{equation}
These relate the dynamics at different indices. The physical curvature perturbation must, however, be reconstructed using the background parameters of each system, so the corresponding curvature spectra need not coincide.

To explore continuous transverse shifts \footnote{The same construction applies to the common shift after exchanging $\nu_+$ and $\nu_-$ throughout.}, we introduce
\begin{equation}
 \chi_{\nu_-} \equiv x^{-\nu_- - 1/2} p_{\nu_-} \,.
\end{equation}
The upper component of the transverse canonical transformation now becomes
\begin{equation}
 \chi_{\nu_- + 1} = -\frac{1}{(2\nu_- + 1)\gamma_T}
 \mathcal B_{1/2-\nu_+} \chi_{\nu_-} \,,
 \label{raw_common_unit_shift}
\end{equation}
in terms of the Bessel operator
\begin{equation}
 \mathcal B_\ell\equiv-\partial_x^2-1+
 \frac{\ell^2-\frac14}{x^2}.
 \label{fixed_Bessel_operator}
\end{equation}
Since $\mathcal B_{1/2-\nu_+}$ is independent of $\nu_-$, iteration generates the positive integer shifts.

One can explore arbitrary shifts by introducing an outgoing integral representation. Write
\begin{equation}
 \chi_\pm(x)
 =\frac{1}{\sqrt{2k}}\int_1^\infty d\rho\,\widehat\chi_\pm(\rho)
     \sqrt{x}\,H_\ell^{(1)}(\rho x),
 \qquad \ell=\tfrac12-\nu_+.
 \label{outgoing}
\end{equation}
The Hankel kernel $h_\ell(\rho,x)=\sqrt{x}\,H_\ell^{(1)}(\rho x)$ selects the outgoing oscillatory branch and obeys
\begin{equation}
 \mathcal B_\ell h_\ell=(\rho^2-1)h_\ell.
\end{equation}
Just as the Fourier transform turns $-i\partial_y$ into multiplication by $\kappa$ in the single-field case, the Hankel kernel turns $\mathcal B_\ell$ into multiplication by $\rho^2-1$ and hence
\begin{equation}
 \widehat\chi_\pm(\nu_-+\alpha;\rho)
 \propto (\rho^2-1)^\alpha\widehat\chi_\pm(\nu_-;\rho).
 \label{BD-construction}
\end{equation}
Here $\nu_+$ and $g$ are held fixed. The weight $\widehat\chi_\pm$ will be normalized so that the outgoing integral reproduces the Bunch–Davies channels in \cref{BD_channels}. Further details on this integral representation are given in \cref{app:BD_normalization}.

\clearpage

\section{Exact power spectrum}
\label{sec:outgoing_solutions}

At nonzero turn, entropy perturbations source curvature. For positive effective isocurvature mass, they decay on superhorizon scales, and curvature freezes. We will outline how the resulting power spectrum depends on the three parameters of power-law inflation.

We take Bunch-Davies initial conditions for both curvature and isocurvature modes. For the two normal modes, this corresponds to \cref{BD_channels}. We then evolve these to the far future, where the curvature momentum asymptotes to
\begin{equation}
 p_\pm \sim \frac{A_\pm}{\sqrt{2k}}x^{1/2-\nu_p} \,,
 \qquad x\to0. \label{asymptotics}
\end{equation}
as a direct consequence of \eqref{coupling-matrix} at small $\eta$.  

To extract the coefficients $A_\pm$, we use the outgoing integral representation \eqref{outgoing}. The equal-frequency Whittaker solutions give a hypergeometric weight. Applying the transverse shift \eqref{BD-construction} gives
\begin{equation}
\begin{aligned}
\label{outgoing_weight}
\widehat\chi_\pm(\rho)={}&
\frac{2^{-\nu_--\frac12\pm ig/2}\sqrt\pi\,
e^{\frac{i\pi}{2}(\frac12-\nu_p)\mp\pi g/4}}
{\Gamma(\nu_-+\frac12\mp ig/2)}
\\
&\times\rho^{\nu_++\frac12}(\rho^2-1)^{\nu_--\frac12\mp ig/2}\\
&\times{}_2F_1\!\left(
\begin{matrix}
\mp ig/2,\ \nu_++\frac12\mp ig/2\\
1\mp ig
\end{matrix};1-\rho^2\right).
\end{aligned}
\end{equation}
At large $x$, the endpoint behavior $\widehat\chi_\pm(\rho)\propto(\rho-1)^{\nu_--\frac12\mp ig/2}$ gives $p_\pm\propto e^{ix}x^{\pm ig/2}$ with the normalization in \cref{BD_channels}. At small $x$, the tail $\widehat\chi_\pm(\rho)\propto \rho^{\nu_p+\nu_--\frac12}$ fixes the coefficient in \cref{asymptotics}. This leads to 
\begin{equation}
\begin{aligned}
\label{coefficients}
A_\pm={}&
\frac{2^{\nu_p-1\mp ig/2}\Gamma(\nu_p)\Gamma(\tfrac12\mp ig/2)}{\pi}
e^{\frac{i\pi}{2}(\nu_p-\frac12)\mp\pi g/4}
\\
&\times
\frac{\Gamma(\nu_++\frac12)\Gamma(\nu_-+\frac12)}
     {\Gamma(\nu_++\frac12\mp ig/2)\Gamma(\nu_-+\frac12\mp ig/2)}.
\end{aligned}
\end{equation}
using the Hankel Mellin integral evaluated in \cref{app:BD_normalization} \footnote{For $\nu_s=i\mu$, $\mu>0$, we analytically continue the complex amplitudes $A_\pm$ before taking their absolute squares. In \cref{absolute_spectrum},
the Gamma-function enhancement then takes the form
\begin{equation}
 \frac{ |\Gamma(\frac{1+\nu_p+i\mu}{2})|^4} {|\Gamma(\frac{1+\nu_p+i(\mu+g)}{2})|^2  |\Gamma(\frac{1+\nu_p+i(\mu-g)}{2})|^2}.
\end{equation}
This is consistent with the findings of~\cite{Huenupi:2026exact} in the quasi-dS limit, $\nu_p\to\tfrac12$.
For $\nu_s=i\mu$, both $\nu_\pm+\tfrac12$ have real part $(1+\nu_p)/2>0$, so the outgoing integral remains valid.}.

\begin{figure}[t]
     \vspace{-40pt}
\centering
 \includegraphics[width=.75\columnwidth]{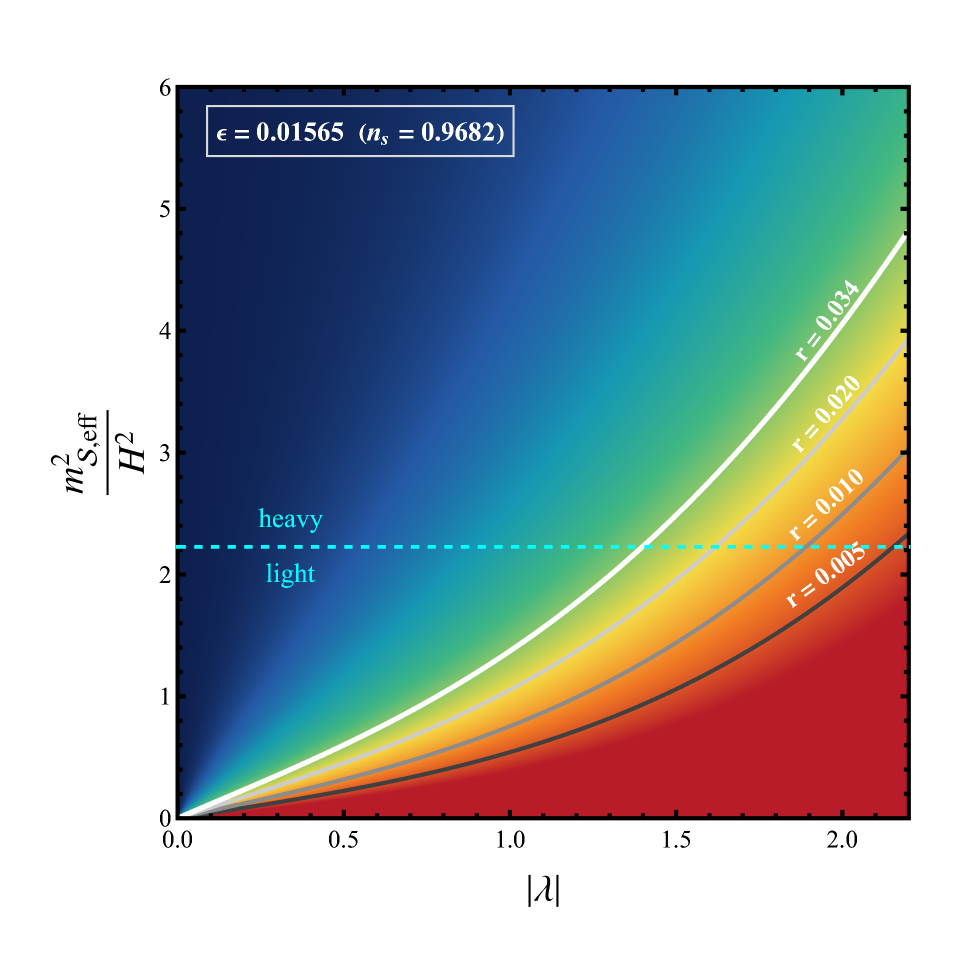}
\vspace{-0.8cm}
 \caption{\it Late-time tensor-to-scalar ratio $r$ as a function of the effective
entropy mass $m_{\mathcal S,\mathrm{eff}}^2/H^2$ and the turn rate $|\lambda|$.
We fix $\epsilon=0.01565$ to match the CMB-only central value
$n_s=0.9682$ of Ref.~\cite{Balkenhol:2025inflation}. The white contour
marks their 95\% upper limit $r=0.034$, and the black contour marks
$r=0.005$. Red indicates smaller values of $r$, and dark blue marks
the single-field value $r=16\epsilon$.
The dashed line separates light entropy fields (below) from heavy
entropy fields (above). At fixed effective entropy mass, increasing
$|\lambda|$ reduces $r$ while leaving $n_s$ unchanged.}
 \label{fig:boundary_slice}
 \vspace{-0.5cm}
\end{figure}

Given these coefficients, the actual curvature modes then asympote to
\begin{equation}
 \mathcal R_{k,\pm}=
 \frac{\nu_p H_k(1-\epsilon)^{\nu_p+1/2}}
 {\sqrt{\epsilon}M_{\rm Pl}k^{3/2}}A_\pm \,, \quad x\rightarrow 0 \,.
\end{equation}
where $H_k = H$ at $k = aH$, i.e.~at horizon crossing. Note that the choice of $H_k$ only specifies the background normalization: the above curvature mode is evaluated in the frozen late-time limit, not at horizon crossing.
The above gives the curvature spectrum in the late-time limit as
\begin{equation}
 \begin{aligned}
 \mathcal P_{\mathcal R}(k)={}&
 \frac{\nu_p^2H_k^2(1-\epsilon)^{2\nu_p+1}}
 {2\pi^2\epsilon M_{\rm Pl}^2}
 \left(|A_+|^2+|A_-|^2\right) \,, \\
 ={} &\frac{H_k^2}{8\pi^2\epsilon M_{\rm Pl}^2} \times \frac{2^{2\nu_p+1}|\Gamma(\nu_p+1)|^2}{\pi}
 (1-\epsilon)^{2\nu_p+1}\\
 &\times\left| \frac{\Gamma(\frac{1+\nu_p+\nu_s}{2}) \Gamma(\frac{1+\nu_p-\nu_s}{2})} {\Gamma(\frac{1+\nu_p+\nu_s+ig}{2})
 \Gamma(\frac{1+\nu_p-\nu_s+ig}{2})}\right|^2 \,.
 \end{aligned}
 \label{absolute_spectrum}
\end{equation}
The first factor in the above gives the single-field quasi-dS spectrum. The second accounts for the modification due to power-law inflation, and approaches unity as $\epsilon\to0$. The third describes entropy sourcing, becomes unity in the geodesic limit ($g=0$), and always exceeds one when $g \neq 0$: isocurvature sourcing enhances the curvature power spectrum.

For power-law inflation, the Gamma-function enhancement is independent of $k$ (compatible with the remaining dilatation symmetry of the background). Turning therefore changes the amplitude but not the power-law tilt:
\begin{equation}
 n_s-1  \equiv\frac{d\ln\mathcal P_{\mathcal R}}{d\ln k}  =-\frac{2\epsilon}{1-\epsilon}.
 \label{curvature_spectral_tilt}
\end{equation}
In contrast, as the amplitude of the tensor power spectrum is unaffected by the isocurvature sourcing, the tensor-to-scalar ratio is suppressed by turning:
 \begin{align}
  r = 16 \epsilon / \left| \frac{\Gamma(\frac{1+\nu_p+\nu_s}{2}) \Gamma(\frac{1+\nu_p-\nu_s}{2})} {\Gamma(\frac{1+\nu_p+\nu_s+ig}{2})
 \Gamma(\frac{1+\nu_p-\nu_s+ig}{2})}\right|^2 \,.
 \end{align}
This suppression opens up the possibility of complying with the observational upper bound, provided the sourcing due to isocurvature is sufficient. At $n_s=0.9682$, sufficiently strong turning and/or light isocurvature mass can reduce $r$ below $0.03$, as shown in Fig.~\ref{fig:boundary_slice}.

\clearpage

\section{Discussion}

We have obtained exact Bunch--Davies modes and the curvature spectrum for two-field power-law inflation with constant $\epsilon$, $\lambda$ and $m_{\mathcal S}^2/H^2$. The Gamma-function enhancement is independent of $k$, so turning changes the amplitude but leaves the spectral tilt \(n_s-1=-2\epsilon/(1-\epsilon)\) unchanged, lowering $r$ at fixed $n_s$ and bringing the predictions into the observationally allowed region.
To our knowledge, these are the first exact solutions for a two-field power-law inflation model whose predictions enter the observed \(n_s\)–\(r\) region. For nonzero turn, curvature freezes when \(m_{\mathcal S,\mathrm{eff}}^2=m_{\mathcal S}^2+H^2\lambda^2>0\); at the boundary, entropy perturbations continue to source curvature, so the late-time spectrum must instead be evaluated at finite time. 
The multifield enhancement has a smooth quasi-dS limit as $\epsilon\to0$, although the normalization remains singular at exactly zero $\epsilon$ for fixed $H$.

The curvature-momentum variable exposes the structure behind the exact solution. Under a specific equal-frequency condition, the coupled equations separate for general two-field backgrounds. In power-law inflation, the resulting Whittaker modes seed the construction away from that locus, where canonical index transformations and an outgoing integral determine the physical modes and their connection coefficients. These solutions provide benchmarks for numerical calculations and analytic approximations, and a starting point for studying finite-duration turns and higher-order correlation functions.

\begin{acknowledgments}
\textit{Acknowledgments.}~We thank Ramy Fitrah Izzah, Gonzalo Palma, Oliver Philcox, Lucas Pinol, Spyros Sypsas and Denis Werth for stimulating discussions on topics closely related to our results. Moreover, we have benefitted from the use of ChatGPT for calculations and checks. MP's work is supported by the NWA through the ORC programme Emergence at All Scales.
\end{acknowledgments}

\appendix
\setcounter{secnumdepth}{2}

\section{Outgoing integral representation}
\label{app:BD_normalization}

In this Appendix, we outline in more detail how the solution to the coupled equation \eqref{coupled-Bessel} can be constructed. 

To start with, we write the curvature momentum as a superposition of outgoing Hankel
functions with a normalized weight $\widehat\chi_\pm(\rho)$,
\begin{equation}
 \begin{aligned}
 p_\pm(x) &= \frac{1}{\sqrt{2k}}\int_1^\infty \widehat\chi_\pm(\rho) K(x,\rho)\,d\rho,\\
 K(x,\rho)&=x^{\nu_- + 1} H_{1/2 - \nu_+}^{(1)}(\rho x).
 \end{aligned} \label{app:outgoing_mode_integral}
\end{equation}
This coincides with the Hankel
representation \eqref{outgoing}, including the power of $x$ that relates
$\chi$ to $p$. {Throughout this work, the integrals are defined for $\operatorname{Im}x>0$ and continued to real $x>0$ using the prescription $x+i0$.} 

For $g\ne0$, the two coupled equations \eqref{coupled-Bessel} can be written as a single fourth-order equation
$\mathfrak D_xp_\pm=0$, with
\begin{equation}
 \mathfrak D_x\equiv\mathcal B_{\nu_s}x\mathcal B_{\nu_p}-\frac{g^2}{x}.
 \label{app:outgoing_fourth_order_operator}
\end{equation}
Evaluating this on the Ansatz \eqref{app:outgoing_mode_integral} amounts to the application of this operator on $K$, which is given by
\begin{equation}
 x^3\mathfrak D_x K=\mathcal M_{\rho} K,
\end{equation}
where
\begin{align}
 \mathcal M_{\rho}={}&
 Q_{\nu_s}(\nu_-+E_{\rho})Q_{\nu_p}(\nu_-+E_{\rho}+1)\notag\\
 &-\left[Q_{\nu_s}(\nu_-+E_{\rho}+2)\right.\notag\\
 &\left.\qquad+Q_{\nu_p}(\nu_-+E_{\rho}+1)+g^2\right]\Theta+\Theta^2 \,,
 \label{app:kernel_operator}
\end{align}
in terms of $E_{\rho}=\rho\partial_{\rho}$ and
\begin{equation}
 Q_\nu(z)=\nu^2-\tfrac14-z(z-1),\quad
 \Theta=\rho^{-2}(\ell^2-E_{\rho}^2).
\end{equation}
Integration by parts transfers $\mathcal M_\rho$ from
the kernel to the weight. The boundary terms vanish
as shown below, yielding
\begin{equation}
 \mathfrak D_xp_\pm=\frac{x^{-3}}{\sqrt{2k}}
 \int_1^\infty (\mathcal M_{\rho}^\dagger \widehat\chi_\pm)K\,d\rho.
\end{equation}
Here $\dagger$ denotes the formal transpose with respect to $d\rho$ without the complex conjugation.
This is the representation of the fourth-order operator in Hankel space.

Importantly, the Hankel-space operator factorises, $\mathcal M_{\rho}^\dagger=\mathcal R_{\rho}\mathcal L_{\rho}$, into the two factors
\begin{equation}
\begin{aligned}
 \mathcal L_{\rho}={}&(1-\rho^2)\partial_{\rho}^2+
 \left[(4\nu_--3)\rho-\frac{1}{\rho}\right]\partial_{\rho}\\
 &+(\nu_++\tfrac12)^2-(2\nu_--1)^2\\
 &-\frac{(\nu_++\tfrac12)(\nu_+-\tfrac32)}{\rho^2}
 -\frac{(2\nu_--1)^2+g^2}{\rho^2-1},
\end{aligned}
\end{equation}
and
\begin{equation}
 \begin{aligned}
 \mathcal R_{\rho}={}&-(\rho^2-1)\partial_{\rho}^2
 -\frac{3\rho^2+1}{\rho}\partial_{\rho}
 \\
 &+\frac{(\nu_++\tfrac12)(\nu_+-\tfrac32)(\rho^2-1)}{\rho^2}.
 \end{aligned}
\end{equation}
 We can therefore construct solutions by imposing the second-order condition $\mathcal L_{\rho} \widehat\chi_\pm=0$. (Note that there are two additional solutions in Hankel space, but these will not give rise to additional independent outgoing modes.)

To get a feeling for these solutions, we first consider their $\rho = 1$ asymptotics.
The Hankel function carries the large-$x$ phase $e^{i\rho x}$. The lower
endpoint $\rho=1$ gives $e^{ix}=e^{-ik\eta}$, the outgoing Bunch--Davies
phase. The weight fixes the accompanying power of $x$. 
Substituting the asympotic behavior $\widehat\chi_\pm(\rho)\propto(\rho-1)^r$ into $\mathcal L_{\rho}\widehat\chi_\pm=0$ near
$\rho=1$ gives $r=\nu_--\tfrac12\pm ig/2$. This leads to the configuration-space asymptotics $p_\pm(x)\propto e^{ix}x^{\nu_--\frac12-r}$ at large $x$. To obtain the power $x^{\pm ig/2}$ in channel $\pm$, we take $r=\nu_--\tfrac12\mp ig/2$. Each Bunch–Davies mode has unit amplitude in its own normalized outgoing channel and zero amplitude in the other outgoing channel and in both incoming channels. These amplitudes uniquely fix the solution \cite{Levinson:1948as}.
Since $\mathcal M_\rho=\mathcal L_\rho^\dagger
\mathcal R_\rho^\dagger$ and
$\mathcal L_\rho\widehat\chi_\pm=0$, two integrations
by parts are enough to eliminate the bulk term.
At infinity the boundary terms vanish by exponential
decay of the Hankel kernel for $\operatorname{Im}x>0$.
At $\rho=1$, the Bessel equation implies
$\mathcal R_\rho^\dagger K=x^2(\rho^2-1)K$.
Since the leading coefficient of $\mathcal L_\rho$
also vanishes linearly there, the boundary terms are
$O((\rho-1)^{\operatorname{Re}\nu_-+1/2})$ for real $g$,
and hence vanish for $\operatorname{Re}\nu_->-1/2$.

To simplify things, we take the above scaling into account, and define
\begin{equation}
 \widehat\chi_\pm(\rho)=
 \mathcal N_\pm \rho^{\nu_++\frac12}
 (\rho^2-1)^{\nu_--\frac12\mp ig/2}\Phi_\pm(\rho) \,,
\end{equation}
including a constant $\mathcal N_\pm$ for normalisation. Substituting this form into $\mathcal L_{\rho}\widehat\chi_\pm=0$ gives the Gauss hypergeometric differential equation for $\Phi_\pm$ in $1-\rho^2$. Its regular solution with
$\Phi_\pm(1)=1$ is
\begin{equation}
 \Phi_\pm(\rho)={}_2F_1\!\left(
 \begin{matrix}
 \mp ig/2,\ \nu_++\frac12\mp ig/2\\
 1\mp ig
 \end{matrix};1-\rho^2\right).
\end{equation}
This therefore leads to the solutions for $p_\pm$ as constructed in the main body of this Letter. Moreover, reconstructing $s_\pm=(x/g)\mathcal{B}_{\nu_p}p_\pm$ gives $s_\pm/p_\pm\to\pm1$ as required for the two BD solutions.

For the late-time limit, the large-$\rho$ asymptotics of the hypergeometric function give
\begin{equation}
 \widehat\chi_\pm(\rho)\sim
 \mathcal N_\pm
 \frac{\Gamma(1\mp ig)\Gamma(\nu_++\frac12)}
 {\Gamma(\nu_++\frac12\mp ig/2)\Gamma(1\mp ig/2)}
 \rho^{\nu_p+\nu_--\frac12}.
\end{equation}
The leading small-$x$ contribution comes from
large-$\rho$. We can then extend the integration limit to zero, since the expansion of the
Hankel function for a small argument gives only subleading contributions
from $0<\rho<1$. The resulting Mellin integral is
\begin{equation}
\begin{aligned}
&x^{\nu_-+1}\int_0^\infty
\rho^{\nu_p+\nu_--\frac12}
H_\ell^{(1)}(\rho x)\,d\rho\\
&=\frac{2^{\nu_p+\nu_--\frac12}}{\pi i}
e^{i\pi\nu_p}\Gamma(\nu_-+\tfrac12)
\Gamma(\nu_p)\,x^{\frac12-\nu_p}.
\end{aligned}
\end{equation}
We take $x$ on the positive imaginary axis first, so that the Hankel function decays exponentially. For $\operatorname{Re}\nu _ \pm> - \tfrac12$ and $\nu_p>0$, continuation to real $x>0$ gives the coefficients $A_\pm$ appearing in \eqref{coefficients}.

\bibliography{references}

@article{Huenupi:2026exact,
  author        = {Huenupi, Javier and Mu\~noz, Claudio and Palma, Gonzalo A. and Sypsas, Spyros},
  title         = {Pushing the Primordial Frontier: Exact Linear Solutions in Multifield Inflation},
  journal       = {arXiv e-prints},
  year          = {2026},
  eprint        = {2606.18248},
  archiveprefix = {arXiv},
  primaryclass  = {astro-ph.CO}
}

@article{Gong:2011uw,
    author = "Gong, Jinn-Ouk and Tanaka, Takahiro",
    title = "{A covariant approach to general field space metric in multi-field inflation}",
    eprint = "1101.4809",
    archivePrefix = "arXiv",
    primaryClass = "astro-ph.CO",
    reportNumber = "CERN-PH-TH-2011-012, YITP-11-9",
    doi = "10.1088/1475-7516/2011/03/015",
    journal = "JCAP",
    volume = "03",
    number = "03",
    pages = "015",
    year = "2011",
    note = "[Erratum: JCAP 02, E01 (2012)]"
}

@article{Cooper:1994eh,
    author = "Cooper, Fred and Khare, Avinash and Sukhatme, Uday",
    title = "{Supersymmetry and quantum mechanics}",
    eprint = "hep-th/9405029",
    archivePrefix = "arXiv",
    reportNumber = "LA-UR-94-569",
    doi = "10.1016/0370-1573(94)00080-M",
    journal = "Phys. Rept.",
    volume = "251",
    pages = "267--385",
    year = "1995"
}

@article{Langlois:2008mn,
    author = "Langlois, David and Renaux-Petel, Sebastien",
    title = "{Perturbations in generalized multi-field inflation}",
    eprint = "0801.1085",
    archivePrefix = "arXiv",
    primaryClass = "hep-th",
    doi = "10.1088/1475-7516/2008/04/017",
    journal = "JCAP",
    volume = "04",
    pages = "017",
    year = "2008"
}

@article{AtacamaCosmologyTelescope:2025blo,
    author = "Louis, Thibaut and others",
    collaboration = "Atacama Cosmology Telescope",
    title = "{The Atacama Cosmology Telescope: DR6 power spectra, likelihoods and {\ensuremath{\Lambda}}CDM parameters}",
    eprint = "2503.14452",
    archivePrefix = "arXiv",
    primaryClass = "astro-ph.CO",
    reportNumber = "FERMILAB-PUB-25-0071-PPD",
    doi = "10.1088/1475-7516/2025/11/062",
    journal = "JCAP",
    volume = "11",
    pages = "062",
    year = "2025"
}

@misc{Huenupi:2026strongmixing,
  author        = {Huenupi, Javier and Mu\~noz, Claudio and Palma, Gonzalo A. and Sypsas, Spyros},
  title         = {Pushing the Primordial Frontier: Cosmological Collider Signatures at Strong Mixing},
  year          = {2026},
  eprint        = {2607.14529},
  archiveprefix = {arXiv},
  primaryclass  = {astro-ph.CO}
}

@misc{Belrhali:2026strongmixing,
  author        = {Belrhali, Nathan and Poisson, Arthur and Renaux-Petel, S\'ebastien},
  title         = {Analytical Cosmological Collider at Strong Mixing in Laplace Space},
  year          = {2026},
  eprint        = {2608.23243},
  archiveprefix = {arXiv},
  primaryclass  = {hep-th}
}

@misc{Huenupi:2026unequalspeeds,
  author        = {Huenupi, Javier and Palma, Gonzalo A. and Sypsas, Spyros},
  title         = {Strongly Mixed Cosmological Collider at Unequal Sound Speeds},
  year          = {2026},
  eprint        = {2610.02138},
  archiveprefix = {arXiv},
  primaryclass  = {astro-ph.CO}
}

@article{Gordon:2000hv,
  author        = {Gordon, Christopher and Wands, David and Bassett, Bruce A. and Maartens, Roy},
  title         = {Adiabatic and Entropy Perturbations from Inflation},
  journal       = {Phys. Rev. D},
  volume        = {63},
  pages         = {023506},
  year          = {2001},
  doi           = {10.1103/PhysRevD.63.023506},
  eprint        = {astro-ph/0009131},
  archiveprefix = {arXiv}
}

@article{Wands:2002twofield,
  author        = {Wands, David and Bartolo, Nicola and Matarrese, Sabino and Riotto, Antonio},
  title         = {An Observational Test of Two-Field Inflation},
  journal       = {Phys. Rev. D},
  volume        = {66},
  pages         = {043520},
  year          = {2002},
  doi           = {10.1103/PhysRevD.66.043520},
  eprint        = {astro-ph/0205253},
  archiveprefix = {arXiv}
}

@article{Lyth:1992,
    author  = "Lyth, D. H. and Stewart, E. D.",
    title   = "{The curvature perturbation in power law (e.g. extended) inflation}",
    journal = "Phys. Lett. B",
    volume  = "274",
    pages   = "168--172",
    year    = "1992",
    doi     = "10.1016/0370-2693(92)90518-9"
}

@article{Renaux-Petel:2015mga,
    author = "Renaux-Petel, S{\'e}bastien and Turzy{\'n}ski, Krzysztof",
    title = "{Geometrical Destabilization of Inflation}",
    eprint = "1510.01281",
    archivePrefix = "arXiv",
    primaryClass = "astro-ph.CO",
    doi = "10.1103/PhysRevLett.117.141301",
    journal = "Phys. Rev. Lett.",
    volume = "117",
    number = "14",
    pages = "141301",
    year = "2016"
}

@article{Chen:2009zp,
    author = "Chen, Xingang and Wang, Yi",
    title = "{Quasi-Single Field Inflation and Non-Gaussianities}",
    eprint = "0911.3380",
    archivePrefix = "arXiv",
    primaryClass = "hep-th",
    doi = "10.1088/1475-7516/2010/04/027",
    journal = "JCAP",
    volume = "04",
    pages = "027",
    year = "2010"
}

@article{Hinterbichler:2026xqf,
    author = "Hinterbichler, Kurt",
    title = "{De Sitter Representations}",
    journal = "arXiv e-prints",
    eprint = "2606.26221",
    archivePrefix = "arXiv",
    primaryClass = "hep-th",
    month = "6",
    year = "2026"
}

@article{Stewart:1993,
    author        = "Stewart, E. D. and Lyth, D. H.",
    title         = "{A more accurate analytic calculation of the spectrum of cosmological perturbations produced during inflation}",
    journal       = "Phys. Lett. B",
    volume        = "302",
    pages         = "171--175",
    year          = "1993",
    doi           = "10.1016/0370-2693(93)90379-V",
    eprint        = "gr-qc/9302019",
    archivePrefix = "arXiv"
}

@misc{Arkani-Hamed:2015bza,
    author = "Arkani-Hamed, Nima and Maldacena, Juan",
    title = "{Cosmological Collider Physics}",
    eprint = "1503.08043",
    archivePrefix = "arXiv",
    primaryClass = "hep-th",
    month = "3",
    year = "2015"
}

@misc{Pinol:2026xnl,
    author = "Pinol, Lucas",
    title = "{New exact bispectrum shapes in multifield inflation}",
    eprint = "2607.15251",
    archivePrefix = "arXiv",
    primaryClass = "hep-th",
    month = "7",
    year = "2026"
}

@misc{Pinol:2026hey,
    author = "Pinol, Lucas",
    title = "{Exact bispectra in strongly mixed multifield inflation}",
    eprint = "2609.38167",
    archivePrefix = "arXiv",
    primaryClass = "hep-th",
    month = "9",
    year = "2026"
}

@article{Achucarro:2010da,
  author        = {Achucarro, Ana and Gong, Jinn-Ouk and Hardeman, Sjoerd and Palma, Gonzalo A. and Patil, Subodh P.},
  title         = {Mass Hierarchies and Non-Decoupling in Multi-Scalar Field Dynamics},
  journal       = {Phys. Rev. D},
  volume        = {84},
  pages         = {043502},
  year          = {2011},
  doi           = {10.1103/PhysRevD.84.043502},
  eprint        = {1005.3848},
  archiveprefix = {arXiv},
  primaryclass  = {hep-th}
}

@article{Achucarro:2012sm,
  author        = {Achucarro, Ana and Gong, Jinn-Ouk and Hardeman, Sjoerd and Palma, Gonzalo A. and Patil, Subodh P.},
  title         = {Effective Theories of Single Field Inflation when Heavy Fields Matter},
  journal       = {JHEP},
  volume        = {05},
  number        = {05},
  pages         = {066},
  year          = {2012},
  doi           = {10.1007/JHEP05(2012)066},
  eprint        = {1201.6342},
  archiveprefix = {arXiv},
  primaryclass  = {hep-th}
}

@article{Bjorkmo:2019fls,
  author        = {Bjorkmo, Theodor},
  title         = {Rapid-Turn Inflationary Attractor},
  journal       = {Phys. Rev. Lett.},
  volume        = {122},
  pages         = {251301},
  year          = {2019},
  doi           = {10.1103/PhysRevLett.122.251301},
  eprint        = {1902.10529},
  archiveprefix = {arXiv},
  primaryclass  = {hep-th}
}

@article{Lucchin:1984yf,
  author        = {Lucchin, Francesco and Matarrese, Sabino},
  title         = {Power-Law Inflation},
  journal       = {Phys. Rev. D},
  volume        = {32},
  pages         = {1316--1322},
  year          = {1985},
  doi           = {10.1103/PhysRevD.32.1316}
}

@article{Sasaki:1986hm,
  author        = {Sasaki, Misao},
  title         = {Large Scale Quantum Fluctuations in the Inflationary Universe},
  journal       = {Prog. Theor. Phys.},
  volume        = {76},
  pages         = {1036--1046},
  year          = {1986},
  doi           = {10.1143/PTP.76.1036}
}

@article{Mukhanov:1988jd,
  author        = {Mukhanov, Viatcheslav F.},
  title         = {Quantum Theory of Gauge-Invariant Cosmological Perturbations},
  journal       = {Sov. Phys. JETP},
  volume        = {67},
  pages         = {1297--1302},
  year          = {1988}
}

@article{Levinson:1948as,
  author  = {Levinson, Norman},
  title   = {The Asymptotic Nature of Solutions of Linear Systems of Differential Equations},
  journal = {Duke Math. J.},
  volume  = {15},
  number  = {1},
  pages   = {111--126},
  year    = {1948},
  doi     = {10.1215/S0012-7094-48-01514-2}
}

@article{Maldacena:2002vr,
    author        = {Maldacena, Juan Martin},
    title         = {Non-Gaussian features of primordial fluctuations in single field inflationary models},
    journal       = {JHEP},
    volume        = {05},
    number        = {05},
    pages         = {013},
    year          = {2003},
    doi           = {10.1088/1126-6708/2003/05/013},
    eprint        = {astro-ph/0210603},
    archivePrefix = {arXiv}
}

@article{Sreenath:2014away,
    author        = {Sreenath, V. and Hazra, Dhiraj Kumar and Sriramkumar, L.},
    title         = {On the scalar consistency relation away from slow roll},
    journal       = {JCAP},
    volume        = {02},
    number        = {02},
    pages         = {029},
    year          = {2015},
    doi           = {10.1088/1475-7516/2015/02/029},
    eprint        = {1410.0252},
    archivePrefix = {arXiv},
    primaryClass  = {astro-ph.CO}
}

@article{Pinol:2024arz,
    author = "Pinol, Lucas",
    title = "{Effective field theory of multifield inflationary fluctuations}",
    eprint = "2405.02190",
    archivePrefix = "arXiv",
    primaryClass = "astro-ph.CO",
    doi = "10.1103/PhysRevD.110.L041302",
    journal = "Phys. Rev. D",
    volume = "110",
    number = "4",
    pages = "L041302",
    year = "2024"
}

@article{MukhanovChibisov:1981,
  author  = {Mukhanov, V. F. and Chibisov, G. V.},
  title   = {Quantum Fluctuations and a Nonsingular Universe},
  journal = {JETP Lett.},
  volume  = {33},
  pages   = {532--535},
  year    = {1981}
}

@article{Starobinsky:1982perturbations,
  author  = {Starobinsky, A. A.},
  title   = {Dynamics of Phase Transition in the New Inflationary Universe Scenario and Generation of Perturbations},
  journal = {Phys. Lett. B},
  volume  = {117},
  pages   = {175--178},
  year    = {1982},
  doi     = {10.1016/0370-2693(82)90541-X}
}

@article{GuthPi:1982,
  author = {Guth, Alan H. and Pi, So-Young},
  title = {Fluctuations in the New Inflationary Universe},
  journal = {Phys. Rev. Lett.}, volume = {49}, pages = {1110}, year = {1982},
  doi = {10.1103/PhysRevLett.49.1110}
}

@article{Planck:inflation2018,
  author = {Akrami, Y. and others}, collaboration = {Planck},
  title = {{Planck} 2018 results. X. Constraints on inflation},
  journal = {Astron. Astrophys.}, volume = {641}, pages = {A10}, year = {2020},
  eprint = {1807.06211}, archiveprefix = {arXiv}
}

@article{Cheung:2007eft,
  author = {Cheung, Clifford and Creminelli, Paolo and Fitzpatrick, A. Liam and Kaplan, Jared and Senatore, Leonardo},
  title = {The Effective Field Theory of Inflation},
  journal = {JHEP}, volume = {03}, pages = {014}, year = {2008},
  eprint = {0709.0293}, archiveprefix = {arXiv}
}

@article{BK:2021,
  author = {Ade, P. A. R. and others}, collaboration = {BICEP/Keck},
  title = {{Improved Constraints on Primordial Gravitational Waves using Planck, WMAP, and BICEP/Keck Observations through the 2018 Observing Season}},
  journal = {Phys. Rev. Lett.}, volume = {127}, pages = {151301}, year = {2021},
  eprint = {2110.00483}, archiveprefix = {arXiv}
}

@article{Christodoulidis:enhanced,
  author = {Christodoulidis, Perseas and Gong, Jinn-Ouk},
  title = {Enhanced power spectra from multi-field inflation},
  journal = {JCAP}, volume = {08}, pages = {062}, year = {2024},
  eprint = {2311.04090}, archiveprefix = {arXiv}
}

@article{Christodoulidis:scaling,
  author = {Christodoulidis, Perseas and Roest, Diederik and Sfakianakis, Evangelos I.},
  title = {Scaling attractors in multi-field inflation},
  journal = {JCAP}, volume = {12}, pages = {059}, year = {2019},
  eprint = {1903.06116}, archiveprefix = {arXiv}
}

@misc{Gorgulho:2026encore,
  author = {Gorgulho, Diogo S. and Putti, Margherita and {Gonzalez Quaglia}, Rodrigo and Dimastrogiovanni, Ema and Fasiello, Matteo and Roest, Diederik},
  title = {Tachyonic Encore: A universal shift of inflationary observables},
  year = {2026}, eprint = {2606.12549}, archiveprefix = {arXiv}
}

@article{Balkenhol:2025inflation,
  author = {Balkenhol, L. and others},
  title = {Inflation at the End of 2025: Constraints on $r$ and $n_s$ Using the Latest {CMB} and {BAO} Data},
  journal = {Open J. Astrophys.},
  volume = {9},
  pages = {164435},
  year = {2026},
  doi = {10.33232/001c.164435},
  eprint = {2512.10613},
  archiveprefix = {arXiv}
}

\end{document}